\documentclass[conference]{IEEEtran}
\IEEEoverridecommandlockouts
\ifCLASSINFOpdf

\else
 
\fi

\usepackage{amsmath}
\usepackage{algorithm}
\usepackage{cite}
\usepackage{amsmath,amssymb,amsfonts}
\usepackage{algorithmic}
\usepackage{cite}
\usepackage{graphicx}
\usepackage{textcomp}
\usepackage{xcolor} 
\usepackage{siunitx}
\usepackage{booktabs}
\usepackage{tabularx}
\usepackage{ctable}
\usepackage{multirow}
\usepackage{caption}
\usepackage{stfloats}
\usepackage{numberedblock}
\usepackage{bm}
\usepackage{bbm}
\usepackage{subcaption}
\begin{document}
\title{On the Robustness of Channel-Based PLA against RIS-Aided Spoofing}
\author{
\IEEEauthorblockN{
Annapurna~Pradhan\IEEEauthorrefmark{1},
Hajar~El~Hassani\IEEEauthorrefmark{1},
Arsenia~Chorti\IEEEauthorrefmark{1}\IEEEauthorrefmark{2}
}
\IEEEauthorblockA{\IEEEauthorrefmark{1}ETIS UMR 8051, CY Cergy Paris University, ENSEA, CNRS, France}
\IEEEauthorblockA{\IEEEauthorrefmark{2}Barkhausen Institut, Dresden gGmbH, Germany\\
Email: annapurna.pradhan@ensea.fr, hajar.el-hassani@ensea.fr, arsenia.chorti@ensea.fr}
\thanks{This work is supported by the ANR under the France 2030 program “PEPR Networks of the Future”, grant FOUNDS ANR-22-PEFT-0010 and HISEC ANR-22-PEFT-0009. The authors have been partially supported by the EC through the Horizon Europe/JU SNS project ROBUST-6G (Grant Agreement no. 101139068), the Horizon Europe COST Action Project 6G-PHYSEC (CA22168), the CNRS IPAL Project CONNECTING, the ENSEA SRV project RETRO, the CYU TalCyb Chair in Cybersecurity, and by the French government under the France 2030.}
}
\maketitle

\begin{abstract}
In this paper, we investigate channel-based physical-layer authentication (PLA) in a reconfigurable intelligent surface (RIS)-assisted system. We consider a legitimate user, Alice, and an attacker, Eve, whose signals reach the authenticating receiver, Bob, through the RIS. To evaluate PLA under a worst-case security scenario, we assume that Eve has full channel knowledge and can control both the RIS phase shifts and her transmit precoder to impersonate Alice. The attack is formulated as a joint optimization problem that minimizes the estimation error between Alice’s legitimate cascaded channel and Eve’s forged channel. Since the problem is nonconvex, an alternating optimization (AO) approach is developed to successively update the RIS configuration and the transmit precoder. We further derive the conditions under which the channels observed by Bob become indistinguishable, particularly for a single RIS-Bob path. Simulation results show that Eve's ability to control the RIS significantly strengthens the spoofing attack in multipath environments and increases the probability of misdetection.
\end{abstract}


\IEEEpeerreviewmaketitle

\section{Introduction}

\IEEEPARstart{T}{}he evolution of wireless communication in the past few decades has witnessed a challenging authentication problem due to an exponential increase in connectivity and data exchange over highly heterogeneous infrastructure. In such scenarios, the conventional authentication methods using cryptography may not be suitable due to high signaling overhead, latency, and computational complexity, specifically in applications involving delay-sensitive IoT deployments \cite{xie2020survey}. These limitations motivated the exploration of lightweight authentication techniques like physical layer authentication (PLA) for addressing the authentication challenges. PLA verifies the legitimacy of a transmitter by analyzing the radio-domain features that are hard to replicate exactly under normal propagation conditions. Rather than relying on upper-layer features, PLA exploits features like wireless channel response, receive signal strength, hardware-induced signatures, or spatial attributes to formulate the authentication test. Basically, the authentication in PLA is designed as a statistical decision-making problem based on the consistency of the obtained wireless channel features with the previously learned legitimate profile. 

Existing literature on PLA has shown its effectiveness as a lightweight security based on the selected features and attack models \cite{xie2020survey}. Recently, angle of arrival (AoA) based authentication has attracted attention because of its inherent spatial features that can be used efficiently to distinguish between the legitimate and malicious transmitters. The studies like \cite{pham2026leveraging} and \cite{srinivasan2024aoa} have examined the AoA-based PLA under impersonation attack and presented its robustness with respect to the spatial position of the adversary, number of antennas, and signal manipulation capability. This provides a first layer of defense against any kind of spoofing attack in the wireless communication system. However, new attack surfaces generated due to the precise manipulation of the electromagnetic waves by introducing a reconfigurable intelligent surface (RIS) can cause serious security threats. 

Recently, communication utilizing RIS has demonstrated a great potential in dynamically controlling the radio propagation environments while manipulating the incoming waves using passive integrated electronic circuits with minimal energy consumption \cite{di2020smart,11095723}. Related research studies on RIS-aided authentication also highlight an important underlying assumption where the RIS is typically treated as a trusted infrastructure component whose configuration serves the legitimate nodes rather than the attacker \cite{senigagliesi2025security}. Under that assumption, RIS is viewed as an enabler of stronger authentication rather than a tool for adversarial signal shaping. Existing RIS-assisted PLA studies generally assume that the RIS is controlled by the legitimate network. A more serious threat arises when an attacker deploys or controls the RIS and uses it to alter the channel observed at the receiver. In this case, the attacker is not limited to modifying the transmitted waveform, but can also adjust the RIS elements to make the received channel resemble that of the legitimate user. This poses a major risk to channel-based PLA, since its authentication decision depends on the reliability of the channel information measured at the receiver.

Motivated by the aforementioned research gap, this work considers a stronger attacker who can jointly optimize the RIS phase shifts and the transmit precoder to impersonate a legitimate user. The attacker operates under a maximum transmit-power budget. We study a multipath RIS-assisted system in which the receiver authenticates users by comparing their estimated channel responses. The spoofing attack is formulated as a joint optimization problem that minimizes the mismatch between the attacker’s forged channel and the legitimate user’s channel while satisfying the power constraint. An alternating optimization (AO) method is proposed to successively update the RIS configuration and the attacker’s precoder. We also derive the conditions under which the two channels become indistinguishable. Finally, numerical results evaluate the effects of RIS compromise, multipath propagation, RIS size, and the number of receiver antennas on the authentication performance.  

The remainder of this paper is organized as follows. Section~II presents the system, channel, and PLA models. Section~III formulates the spoofing attack under a compromised RIS and a transmit power constraint and develops a proposed AO approach for jointly designing the RIS phase shifts and the attacker’s precoder. Section~IV presents and discusses the numerical results. Finally, Section~V concludes the paper.

\section{System Model}

\begin{figure*}[t]
	\centerline {\includegraphics[width=0.98\linewidth, height=5.2 cm]{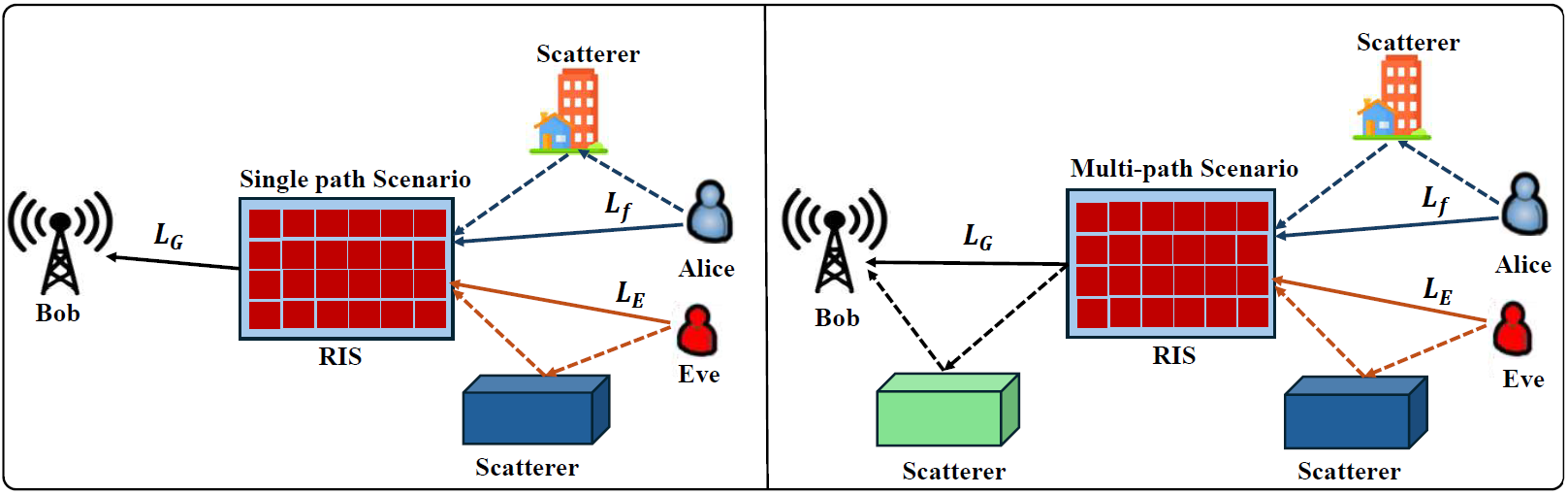}}
	\caption{Multipath physical layer authentication system with a legitimate user Alice, an attacker Eve, a compromised RIS, and the authenticating receiver Bob.}
	\label{fig1}
	\vspace{-4 mm}
\end{figure*}
We consider an uplink system shown in Fig. \ref{fig1}, where a receiver, referred to as Bob, aims to authenticate a legitimate user Alice, in the presence of a malicious attacker Eve. Alice is equipped with a single antenna, while Bob is equipped with a uniform linear array (ULA) of $M$ antennas. The communication between Alice and Bob is assisted by a reconfigurable intelligent surface (RIS) composed of $N$ reflecting elements. The direct Alice-Bob link is assumed to be blocked, and communications can only occur via RIS. Eve is equipped with a ULA of $N_T$ antennas and attempts to impersonate Alice by jointly designing her transmit precoder and maliciously modifying the RIS configuration. The direct Eve–Bob link is also assumed to be blocked, and Eve’s signal reaches Bob only through the RIS. The Alice–RIS, Eve–RIS, and RIS–Bob links are assumed to experience multipath propagation.  Additionally, we assume that Bob has full knowledge of the RIS configuration and controls it during the initial channel estimation. All channels are considered quasi-static during the association and verification phases. Therefore, the propagation channels remain unchanged over the considered authentication interval, while the RIS configuration may be modified by Eve during the attack.
 
During the association phase, Bob controls the RIS and sets a legitimate configuration that is used to estimate and store Alice’s reference cascaded channel. During the verification phase, Eve is assumed to compromise the wireless RIS control link and silently replace the legitimate RIS configuration with a forged one. Bob is unaware of this modification and continues to perform authentication using the reference channel obtained during the association phase.

The RIS has $N$ reflecting elements separated by a distance $d= \lambda_c/2$ where $\lambda_c$ denotes the carrier wavelength. Each RIS element applies a unit-modulus phase shift $\phi_{n}$ to the incident baseband signal, where $\omega_n = e^{j \phi_{n}}, \forall n \in \{1, \hdots, N\}$. The legitimate RIS configuration selected by Bob is represented by
\begin{equation}
\boldsymbol{\Omega}_B=\operatorname{diag}\left(e^{j\bar{\phi}_1},e^{j\bar{\phi}_2},\ldots,e^{j\bar{\phi}_N}\right)
\end{equation}
where $\bar{\phi}_n$ is the phase shift applied by the $n$-th RIS element during the association phase. During the spoofing attack, Eve replaces the legitimate configuration with 
\begin{equation}
\boldsymbol{\Omega}_E=\operatorname{diag}\left(e^{j\phi_1},e^{j\phi_2},
    \ldots,e^{j\phi_N}\right)
\end{equation}
where $\phi_n$ is the phase shift maliciously selected by Eve for the $n$-th RIS element. 

The signal transmission occurs at millimeter-wave (mmWave) frequencies. Bob’s and Eve’s ULAs use an inter-antenna spacing $d$, and Bob's array is assumed to have a $120^{\circ}$ field-of-view. Let $\mathbf{f} \in \mathbb{C}^{N\times 1}$ denote the Alice-RIS channel, $\mathbf{G} \in \mathbb{C}^{M \times N}$ the RIS-Bob channel, and $\mathbf T\in\mathbb C^{N\times N_T}$ the Eve-RIS channel. During the association phase, the RIS is controlled by Bob, and the Alice-RIS-Bob cascaded channel can be represented as $\mathbf{h}_{A} =\mathbf{G}\,\mathbf{\Omega}_B\,\mathbf{f} \in \mathbb{C}^{M\times 1}$. This channel is used as the legitimate reference for subsequent authentication. During the verification phase, Eve applies a transmit precoder $\mathbf q\in \mathbb{C}^{N_T\times1}$ and maliciously sets the RIS configuration to $\mathbf{\Omega}_{\mathrm E}$. Hence, the Eve-RIS-Bob cascaded channel is represented as $\mathbf{h}_{E} = \mathbf{G}\mathbf{\Omega}_E \mathbf{T} \mathbf{q} \in \mathbb{C}^{M\times 1}$. Eve’s precoder is subject to the transmit-power constraint $\|\mathbf{q}\|^2 \leq P_E,$ where $P_E$ denotes Eve’s maximum available transmit power. Eve jointly designs $\mathbf q$ and $\mathbf\Omega_{\mathrm E}$ to make $\mathbf h_{\mathrm{E}}$ resemble the legitimate reference channel $\mathbf h_{\mathrm{A}}$ as closely as possible.

\subsection{Channel Model}
\vspace{-1mm}
Due to reflections and scattering from objects in the propagation environment, the transmitted signal may reach the receiver through multiple paths. At millimeter-wave frequencies, however, only a limited number of propagation paths typically carry significant power. We therefore adopt a narrowband geometric channel model. For a $K$-element ULA, the normalized array-response vector associated with an angle $\theta$ is defined as 
\begin{equation}
    \mathbf{e}_K(\theta) = \frac{1}{\sqrt{K}}\left[1,\,e^{-j \kappa  d \sin\theta},\,\ldots,\,e^{-j(K-1)\kappa d \sin\theta}\right]^T
\end{equation}
where $\kappa=2\pi/\lambda_c$. For a channel comprising $L$ spatially resolvable paths with angle vector $\mathbf{\theta} = [\theta_1,\ldots,\theta_L]^T$, the corresponding array-response matrix is
\begin{equation}
\mathbf{E}_K(\mathbf{\theta}) = [\mathbf{e}_K(\theta_1),\,\ldots,\,\mathbf{e}_K(\theta_L)]  \in\mathbb C^{K\times L}  
\end{equation}
In this model, a resolvable path refers to a propagation component having a spatial signature that can be distinguished from those of the other paths by the corresponding antenna array. We consider a generic channel between a transmitter equipped with $K_t$ antennas and a receiver equipped with $K_r$ antennas. Let $L$ denote the number of resolvable paths, $\boldsymbol{\phi}$ the vector of angles of departure (AoDs) from the transmitter, $\boldsymbol{\theta}$ the vector of angles of arrival (AoAs) at the receiver, and $\mathbf{\Gamma} = \operatorname{diag} \left( \gamma_1,\ldots,\gamma_L \right)$ the diagonal matrix containing the complex path gains independently and identically distributed as $\mathcal{CN}(0, 1)$. The corresponding geometric channel is modeled as 
\begin{equation} 
\mathbf{H} = \mathbf{E}_{K_r}(\boldsymbol{\theta}) \ \mathbf{\Gamma} \ \mathbf{E}_{K_t}^{H}(\boldsymbol{\phi}) \in\mathbb{C}^{K_r\times K_t} 
\label{eq:generic_geometric_channel} 
\end{equation} 
The channel normalization factors and link-dependent large-scale attenuation terms are assumed to be incorporated into the complex path gains. Using \eqref{eq:generic_geometric_channel}, the channels of the considered system are described as follows. 

\subsubsection{Alice-RIS Channel} 
The Alice--RIS channel contains $L_f$ resolvable paths. Since Alice is equipped with a single antenna, the channel is fully characterized by the AoAs at the RIS and the corresponding complex path gains. It is modeled as 
\begin{equation} 
\mathbf{f} = \mathbf{E}_{N}(\boldsymbol{\theta}_f) \mathbf{\Gamma}_f\mathbf{1}_{L_f} \ \in\mathbb{C}^{N\times 1} 
\label{eq:alice_ris_channel} 
\end{equation} 
where $\boldsymbol{\theta}_f = [\theta_{f,1},\ldots,\theta_{f,L_f}]^T$ contains the AoAs at the RIS,  $\mathbf{\Gamma}_f = \operatorname{diag} \left( \gamma_{f,1},\ldots,\gamma_{f,L_f} \right)$, and $\mathbf{1}_{L_f}$ denotes the all-ones vector of length $L_f$. The transmit array response reduces to $\mathbf{1}_{L_f}$ since Alice has a single transmit antenna. 

\subsubsection{RIS-Bob Channel} 
The RIS-Bob channel contains $L_G$ resolvable paths and is modeled as 
\begin{equation} \mathbf{G} = \mathbf{E}_{M}(\boldsymbol{\theta}_G) \mathbf{\Gamma}_G \mathbf{E}_{N}^{H}(\boldsymbol{\phi}_G) \in\mathbb{C}^{M\times N} 
\label{eq:ris_bob_channel} 
\end{equation} 
where $\boldsymbol{\phi}_G = [\phi_{G,1},\ldots,\phi_{G,L_G}]^T$ contains the AoDs from the RIS, $\boldsymbol{\theta}_G = [\theta_{G,1},\ldots,\theta_{G,L_G}]^T$ contains the AoAs at Bob, and $\mathbf{\Gamma}_G = \operatorname{diag} \left( \gamma_{G,1},\ldots,\gamma_{G,L_G} \right)$  contains the corresponding complex path gains. 

\subsubsection{Eve-RIS Channel} 
Eve is equipped with an $N_T$-element transmit ULA. Hence, the Eve--RIS channel depends on both the AoDs from Eve and the AoAs at the RIS. For $L_E$ resolvable Eve-RIS paths, the channel is modeled as 
\begin{equation} 
\mathbf{T} = \mathbf{E}_{N}(\boldsymbol{\theta}_E) \mathbf{\Gamma}_E \mathbf{E}_{N_T}^{H}(\boldsymbol{\phi}_E) \in\mathbb{C}^{N\times N_T} 
\label{eq:eve_ris_channel} 
\end{equation} 
where $\boldsymbol{\phi}_E = [\phi_{E,1},\ldots,\phi_{E,L_E}]^T$ contains the AoDs from Eve,  $\boldsymbol{\theta}_E = [\theta_{E,1},\ldots,\theta_{E,L_E}]^T$ contains the AoAs at the RIS, and  $\mathbf{\Gamma}_E = \operatorname{diag} \left( \gamma_{E,1},\ldots,\gamma_{E,L_E} \right)$ contains the corresponding complex path gains.

\vspace{-1mm}
\subsection{Physical-Layer Authentication}
Bob employs channel-based PLA to decide whether a received transmission originates from Alice or Eve. The authentication problem is formulated using the hypotheses \begin{equation}
\begin{aligned}
\mathcal{H}_0 &: \text{Alice is transmitting}, &
\mathcal{H}_1 &: \text{Eve is transmitting} \nonumber
\end{aligned}
\end{equation}
Since both Alice's and Eve's signals reach Bob through the RIS, Bob uses the estimated cascaded channel as the authentication feature. The PLA procedure consists of an association phase and a verification phase.
During the association phase, Bob controls the RIS and applies the legitimate configuration $\mathbf{\Omega}_{\mathrm B}$. Alice transmits a known pilot symbol $x_0$, normalized such that $\mathbb{E}\!\left[|x_0|^2\right]=1$. Assuming perfect channel estimation, Bob then obtains and stores the reference estimate $\bar{\mathbf{h}}$ of Alice's legitimate cascaded channel $\bar{\mathbf{h}}=\mathbf h_A=\mathbf G\mathbf{\Omega}_{\mathrm B}\mathbf f$. During the verification phase, Bob estimates the current cascaded channel as 
\begin{equation}
\hat{\mathbf h}=
\begin{cases}
\displaystyle
\mathbf h_A,
& \mathcal{H}_0\\[2mm]
\displaystyle
\mathbf h_E
\left(
\mathbf q,\mathbf{\Omega}_{\mathrm E}
\right),
& \mathcal{H}_1
\end{cases}
\label{eq:verification_channel_estimate}
\end{equation}
where $\mathbf h_E\left(\mathbf q,\mathbf{\Omega}_{\mathrm E}\right)=\mathbf G\mathbf{\Omega}_{\mathrm E}\mathbf T\mathbf q$ is Eve's forged cascaded channel. Bob is assumed to be unaware that the legitimate RIS configuration $\boldsymbol{\Omega}_B$ is replaced by the Eve-controlled configuration $\boldsymbol{\Omega}_E$. Bob then compares the current channel estimate with the stored legitimate reference using the Euclidean-distance statistic as in \cite{baracca2012physical}  
\begin{equation}
\zeta=\left\|\hat{\mathbf h}-\bar{\mathbf h}\right\|^2
\label{eq:authentication_statistic}
\end{equation}
The authentication decision is taken by Bob according to the following conditions
\begin{equation}
\widehat{\mathcal H}=
\begin{cases}
\mathcal{H}_0 & \text{if } \zeta < \tau \quad \text{(accept as Alice)} \\ 
 \mathcal{H}_1 & \text{if } \zeta \geq \tau \quad \text{(reject)}
\end{cases}
\label{eq:authentication_decision}
\end{equation}
where $\tau$ is the authentication threshold. A smaller threshold increases Bob's rejection rate, whereas a larger threshold increases the probability that Eve is accepted. Two authentication errors are considered. A false alarm occurs when Bob rejects Alice under $\mathcal H_0$, whereas a misdetection occurs when Bob accepts Eve under $\mathcal H_1$. Their probabilities are
\begin{equation}
P_{\mathrm{FA}}
=\Pr\left[\zeta\geq\tau\,\middle|\,\mathcal H_0\right], 
\quad P_{\mathrm{MD}}=\Pr\left[\zeta<\tau\,\middle|\,\mathcal H_1 \right]
\label{eq:probabilities}
\end{equation}

\section{Problem Formulation and Solution}
\vspace{-2mm}
Eve aims to make her forged cascaded channel resemble the legitimate cascaded channel acquired by Bob during the association phase. To this end, Eve jointly optimizes her transmit precoder $\mathbf q$ and the malicious RIS configuration $\mathbf{\Omega}_{E}$. The resulting optimization problem is formulated as
\begin{subequations}
\label{prob:joint_problem}
\begin{align}
\mathcal P_0:\quad
\min_{\mathbf{\Omega}_E, \mathbf{q}} \quad
& \left\| \mathbf{G} \mathbf{\Omega}_E \mathbf{T} \mathbf{q} - \mathbf{G} \mathbf{\Omega}_B \mathbf{f} \right\|^2 \\
\text{s.t.} \quad
& |\omega_n|=1, \quad n=1,\ldots,N, \\
& \|\mathbf{q}\|^2 \le P_E
\label{prob:power_constraint}
\end{align}
\end{subequations}
where $P_E$ denotes Eve's maximum transmit power.
Problem $\mathcal P_0$ is nonconvex due to the unit-modulus constraints of RIS phase shifts and its bilinear coupling with the precoding $\mathbf{q}$ in the objective function. We therefore adopt an AO method where $\mathcal{P}_0$ is decomposed into two subproblems and solved iteratively. We first solve the RIS subproblem with fixed precoding, then the precoder subproblem with fixed RIS configuration.

\subsection{RIS Phase Optimization}
\vspace{-1mm}
In this subproblem, we optimize the RIS phase shift $\mathbf{\Omega}_E$ while fixing the precoding $\mathbf{q}$. The forged cascaded channel can be written as $\mathbf{h}_E = \mathbf G\mathbf\Omega_{\mathrm E}\mathbf T\mathbf q=\mathbf A\boldsymbol{\omega}$ where $\mathbf A=\mathbf G\operatorname{diag}(\mathbf t_{\mathbf q})$ and $\mathbf t_{\mathbf q}=\mathbf T\mathbf q$. The RIS optimization subproblem is written as
\begin{subequations}
\label{prob:ris_original}
\begin{align}
\mathcal P_{\mathrm{1}}:\quad
\underset{\boldsymbol{\omega}}{\operatorname{minimize}}
\quad &
\left\|
\mathbf A\boldsymbol{\omega}-\mathbf h_A
\right\|^2
\\
\operatorname{subject\ to}\quad
&
|\omega_n|=1,
\qquad n=1,\ldots,N
\end{align}
\end{subequations}
This subproblem is quadratic program, which is nonconvex because of the unit-modulus constraint. To solve it, we use the semidefinite relaxation (SDR). The objective function is expanded as
\begin{equation}
    \|\mathbf{A}\boldsymbol{\omega} - \mathbf{h}_A\|^2 = \boldsymbol{\omega}^H\mathbf{A}^H\mathbf{A}\boldsymbol{\omega} - 2 \, \text{Re}\{\mathbf{h}_A^H\mathbf{A}\boldsymbol{\omega}\} + \|\mathbf{h}_A\|^2
\end{equation}
 The term $\boldsymbol{\omega}^H\mathbf{A}^H\mathbf{A}\boldsymbol{\omega}$ is quadratic in $\boldsymbol{\omega}$, while the term $-2\,\text{Re}\{\mathbf{h}_A^H\mathbf{A}\boldsymbol{\omega}\}$ is linear in $\boldsymbol{\omega}$. To convert it into a quadratic form, we follow the standard homogenization technique \cite{wang2020intelligent}, where we introduce the augmented vector $\tilde{\boldsymbol{\omega}} = [\boldsymbol{\omega}^T,1]^T$, where $|\tilde{\omega}_n|=1, \forall n = 1,\ldots, N+1$, and construct the Hermitian matrix 
\begin{equation}
    \mathbf{C}=\begin{bmatrix} \mathbf{A}^H\mathbf{A} & -\mathbf{A}^H\mathbf{\mathbf{h}_A} \\ -\mathbf{\mathbf{h}_A}^H\mathbf{A} & 0 \end{bmatrix} 
\end{equation}
The objective can then be expressed as $\|\mathbf{A}\boldsymbol{\omega} - \mathbf{h}_A\|^2 =\widetilde{\boldsymbol{\omega}}^H
\mathbf C
\widetilde{\boldsymbol{\omega}}$. We define $\mathbf W = \widetilde{\boldsymbol{\omega}}
\widetilde{\boldsymbol{\omega}}^H$.
The subproblem $\mathcal{P}_1$ can then be expressed as
\begin{subequations}
\begin{align}
\mathcal P_{\mathrm{1a}}:\quad \underset{\mathbf W}{\operatorname{minimize}}
\quad &
\operatorname{Tr}(\mathbf C\mathbf W)
\\
\operatorname{subject\ to}\quad
&
\mathbf W\succeq\mathbf 0,
\\
&
[\mathbf W]_{n,n}=1,
\ n=1,\ldots,N+1,
\\
&
\operatorname{rank}(\mathbf W)=1
\end{align}
\end{subequations}
The problem $\mathcal{P}_{1a}$ is still non-convex because of the rank-$1$ constraint. We hence drop it, which yields the SDR problem as
\begin{subequations}
\label{prob:ris_sdr}
\begin{align}
\mathcal P_{\mathrm{1b}}:\quad \underset{\mathbf W}{\operatorname{minimize}}
\quad &
\operatorname{Tr}(\mathbf C\mathbf W)
\\
\operatorname{subject\ to}\quad
&
\mathbf W\succeq\mathbf 0,
\\
&
[\mathbf W]_{n,n}=1,
\  n=1,\ldots,N+1
\end{align}
\end{subequations}
The Problem $\mathcal{P}_{1b}$ is now a convex SDP and
can be solved using standard convex optimization solvers like CVX \cite{grant2014cvx}.
If the optimal solution $\mathbf W^\star$ has rank one, the RIS phase vector can be recovered directly. Otherwise, Gaussian randomization is employed.

\subsection{Precoder Optimization}
\vspace{-1mm}
For a fixed RIS configuration $\mathbf{\Omega}_{\mathrm E}$, the problem $\mathcal P_0$ reduces to the optimization of Eve's precoding vector $\mathbf q$. The resulting subproblem is
\begin{subequations}
\label{prob:precoder_optimization}
\begin{align}
\mathcal P_{\mathrm 2}:\quad
\underset{\mathbf{q}}{\operatorname{minimize}}
\quad &
\left\|
\mathbf{G} \mathbf{\Omega}_E \mathbf{T} \mathbf{q}-\mathbf{h}_A
\right\|^2
\\
\operatorname{subject\ to}\quad
&
\|\mathbf q\|^2\leq P_E
\end{align}
\end{subequations}
Problem $\mathcal{P}_2$ is a convex 
quadratically constrained quadratic program (QCQP) and the problem can be solved directly using a standard convex optimization solver such as CVX.
The proposed AO algorithm is summarized in Algorithm~\ref{AO}.

\renewcommand{\algorithmicrequire}{\textbf{Input:}} 
\renewcommand{\algorithmicensure}{\textbf{Output:}} 

\begin{algorithm}[H] 
\caption{AO algorithm for joint RIS phase shift and precoder optimization} 
\label{AO} 
\begin{algorithmic}[1]

\REQUIRE $\mathbf{G}$, $\mathbf{T}$, $\mathbf{f}$, $\mathbf{\Omega}_{B}$,
power budget $P_E$, maximum number of iterations $K_{\max}$,
convergence tolerance $\epsilon$, initial feasible
$\boldsymbol{\omega}^{(0)}$, $\mathbf{q}^{(0)}$, $\zeta^{(0)}$, and $k=0$
\STATE Repeat

\STATE $k\leftarrow k+1$

\STATE Solve $\mathcal{P}_1$ via CVX
to obtain $\mathbf{W}^{(k)}$, and recover
$\bm{\omega}^{(k)}$ via Gaussian randomization

\STATE Solve $\mathcal{P}_2$ via CVX
to obtain $\mathbf{q}^{(k)}$

\STATE Compute $\zeta^{(k)}
= \left\| \mathbf{G}\operatorname{diag}\!\left(\boldsymbol{\omega}^{(k)}\right)
\mathbf{T}\mathbf{q}^{(k)}-\mathbf{h}_A
\right\|^2$

\STATE \textbf{Until}
\[
\frac{
\left|\zeta^{(k)}-\zeta^{(k-1)}\right|
}{
\max\left\{\zeta^{(k-1)},1\right\}
}
<\epsilon
\quad \text{or} \quad
k=K_{\max}
\]

\ENSURE
$\bm{\Omega}_{E}^{\star}
=\operatorname{diag}\!\left(\bm{\omega}^{(k)}\right)$
and
$\bm{q}^{\star}=\bm{q}^{(k)}$

\end{algorithmic}
\end{algorithm}

\subsection{Indistinguishability condition for single-path RIS--Bob channel}
When the RIS--Bob channel contains a single resolvable path, i.e., $L_G=1$, the channel matrix $\mathbf G$ in \eqref{eq:ris_bob_channel} has rank one and can be expressed as $\mathbf G = \gamma_G \mathbf e_M(\theta_G) \mathbf e_N^H(\phi_G)$.

Consequently, both Alice's and Eve's cascaded channel lie in the same one-dimensional spatial subspace at Bob. In particular, Alice's channel is given by 
 \begin{equation}
\mathbf h_A=\gamma_G\mathbf e_M(\theta_G)z_A
 \end{equation}
 \vspace{3pt}
where $z_A = \mathbf e_N^H(\phi_G) \mathbf\Omega_{\mathrm B}\mathbf f$. Similarly, Eve's forged cascaded channel can be written as
$\mathbf h_E=\gamma_G \mathbf e_M(\theta_G) \mathbf a^H(\boldsymbol{\omega})\mathbf q$
where $\mathbf a^H(\boldsymbol{\omega})= \mathbf e_N^H(\phi_G)
\operatorname{diag}(\boldsymbol{\omega})
\mathbf T$. Since both channels share the same receive steering vector
$\mathbf e_M(\theta_G)$, exact indistinguishability reduces to the
scalar matching condition
\begin{equation}
\mathbf a^H(\boldsymbol{\omega})\mathbf q = z_A
\label{eq:single_path_matching_condition}
\end{equation}
Hence, for a fixed RIS phase vector satisfying $\mathbf a(\boldsymbol{\omega})\neq\mathbf 0$, only the component of $\mathbf q$ aligned with $\mathbf a(\boldsymbol{\omega})$ contributes to the scalar product in \eqref{eq:single_path_matching_condition}. Any component orthogonal to $\mathbf a(\boldsymbol{\omega})$ does not affect the received channel and only increases the transmit power. Therefore, the precoder can be chosen parallel to $\mathbf a(\boldsymbol{\omega})$, yielding 
\begin{equation}
\mathbf q^\star = \frac{\mathbf a(\boldsymbol{\omega})z_A}{ \|\mathbf a(\boldsymbol{\omega})\|^2}
\end{equation}
The corresponding required transmit power is
\begin{equation}
\|\mathbf q^\star\|^2=\frac{|z_A|^2}{\|\mathbf a(\boldsymbol{\omega})\|^2}
\end{equation}
Therefore, exact indistinguishability is achievable if and only if Eve can select a unit-modulus RIS phase vector such that
\begin{equation}
\max_{\substack{|\omega_n| = 1,\, n = 1,\ldots,N }}
\|\mathbf a(\boldsymbol{\omega})\|
\geq
\frac{|z_A|}{\sqrt{P_E}}
\label{eq:single_path_feasibility_condition}
\end{equation}
For $L_G=1$, the RIS-Bob channel is rank one, so all RIS-assisted signals arrive at Bob along the same spatial direction, independent of the number of receive antennas. Consequently, Bob cannot distinguish Alice from Eve using spatial information alone. By jointly optimizing the RIS phase shifts and precoder, Eve can maximize the effective channel gain observed at Bob. The feasibility condition in (24) depends on Eve's location through the Eve--RIS channel $\mathbf T$. Exact indistinguishability is therefore feasible when this gain satisfies \eqref{eq:single_path_feasibility_condition}. In this case, Eve’s additional antennas $N_T>1$ provide only beamforming gain and reduce the required transmit power for successful impersonation. Therefore, the feasibility of exact impersonation for $L_G=1$ is possible but is mainly determined by Eve’s maximum achievable effective gain and power budget $P_E$.

\subsection{Indistinguishability Condition for Multipath RIS-Bob Channel}
In case of multipath propagation, the RIS-Bob channel contains $L_G \geq 1$ resolvable paths. By substituting the geometric channel models \eqref{eq:ris_bob_channel}-\eqref{eq:eve_ris_channel} into the cascaded channels gives
\begin{align}
    \mathbf{h}_A &= \mathbf{E}_M(\mathbf{\theta}_G)\,\mathbf{\Gamma}_G\,\bm{z}_A, \\
    \mathbf{h}_E &= \mathbf{E}_M(\mathbf{\theta}_G)\,\mathbf{\Gamma}_G\,\widehat{\mathbf{A}}^H(\mathbf{\boldsymbol{\omega}}) \mathbf{q}
\end{align}
where $\bm{z}_A = \mathbf{E}_N^H(\boldsymbol{\phi}_G)\,\mathbf{\Omega}_B\,\mathbf{f}$ is the coefficient vector and $\widehat{\mathbf{A}}^H(\mathbf{\boldsymbol{\omega}}) = \mathbf{E}_N^H(\boldsymbol{\phi}_G)\,\mathrm{diag}(\mathbf{\boldsymbol{\omega}})\,\mathbf{T}$ the coefficient matrix representing Alice's and Eve's projections onto the $L_G$ resolvable spatial directions at Bob, respectively. Assuming distinct RIS--Bob paths and nonzero path gains, the matrix $\mathbf{E}_M(\mathbf{\theta}_G)\mathbf{\Gamma}_G$ has full column rank when $M \geq L_G$. Therefore, exact indistinguishability at Bob is equivalent to
\begin{equation}
\widehat{\mathbf{A}}^H(\boldsymbol{\omega})\mathbf q = z_A
\label{eq:multie_path_matching_condition}
\end{equation}
\par\vspace*{0.03in}
For a single-antenna attacker ($N_T = 1$), $\widehat{\mathbf{A}}(\bm{\omega})=\widehat{\mathbf{a}}(\bm{\omega})$ reduces to a vector. Since the precoder $q$ is now a scalar, \eqref{eq:multie_path_matching_condition} simplifies to
\begin{equation}
    q\,\widehat{\mathbf{a}}^H(\bm{\omega}) = \bm{z}_A 
\label{eq:Aw_def}
\end{equation}
Here, \eqref{eq:Aw_def} has a solution only if Eve can choose the RIS phase vector such that $\widehat{\mathbf{a}}^H(\bm{\omega})$ is collinear with $\bm{z}_A$, i.e., $\widehat{\mathbf{a}}^H(\bm{\omega}) = \alpha\,\bm{z}_A, \alpha \neq 0$. When this condition holds, the required scalar precoder is $q^{\star} = 1/\alpha$ and the required transmit power is  
\begin{equation}
    |q^{\star}|^2 =  \frac{\|\bm{z}_A\|^2}{\|\widehat{\mathbf{a}}^H(\bm{\omega})\|^2}
    \label{eq:q_star_mag}
\end{equation}
Therefore, for a single-antenna Eve, exact indistinguishability in the multipath RIS-Bob channel is possible if Eve can choose a unit-modulus RIS phase vector $\boldsymbol{\omega}$ such that $\widehat{\mathbf{a}}^H(\bm{\omega})$ is collinear with $\bm{z}_A$ and
\begin{equation}
    \min_{\substack{|\omega_n| = 1,\, n = 1,\ldots,N }} \frac{\|\bm{z}_A\|^2}{\|\widehat{\mathbf{a}}^H(\bm{\omega})\|^2} \leq P_E
    \label{eq:feasibility_LG}
\end{equation}
When these conditions hold, the RIS phases provide Eve with enough spatial degrees of freedom to reproduce Alice's cascaded channel across all $L_G$ resolvable AoA directions simultaneously. For $(L_G > 1)$, additional Eve antennas increase the rank of Eve’s effective coefficient matrix, making impersonation easier.

\section{Simulation results}
In this section, we evaluate Eve’s ability to reproduce Alice’s legitimate cascaded channel by jointly optimizing the RIS configuration and her precoder and compare with the baseline scheme in \cite{senigagliesi2025security}, where Eve optimizes only her precoder while keeping the RIS phase shift fixed. The AoAs at Bob are independently drawn from a uniform distribution over $[-\pi/6,\pi/6]$, whereas the remaining AoAs and AoDs are uniformly distributed over $[-\pi/2,\pi/2]$. The value of $P_E$ is set to 30 dBm for evaluating the performance of the proposed scheme. All results are averaged over 1000 random channel realizations.
\begin{figure*}[t]
    \centering
    \begin{subfigure}[t]{0.32\textwidth}
        \centering
        \includegraphics[width=\textwidth]{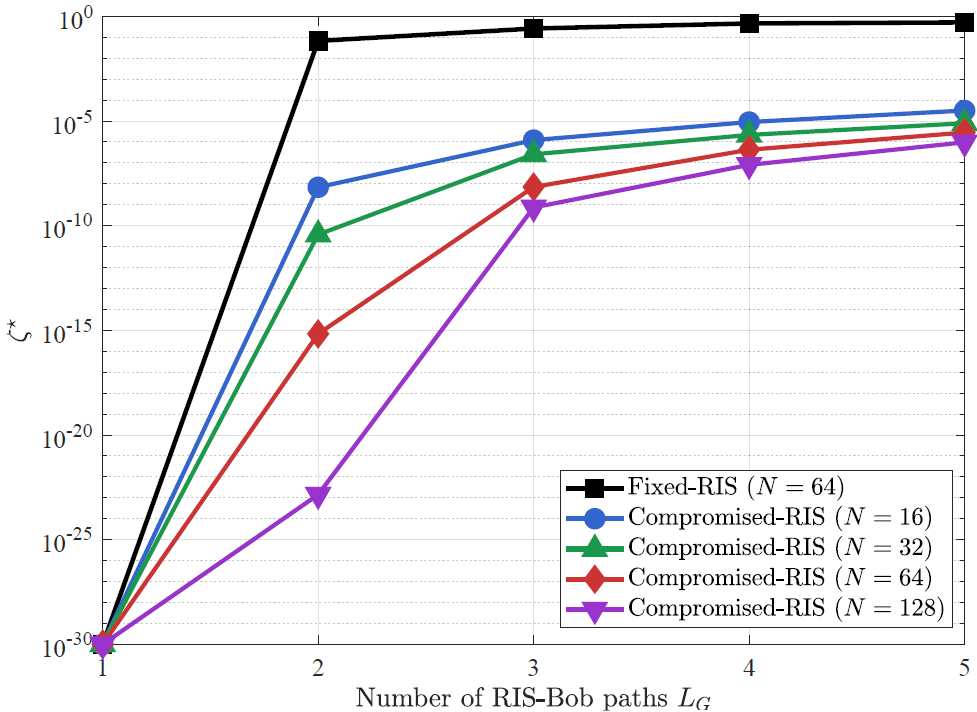}
        \subcaption{$\zeta$ versus $L_G$}
        \label{fig2a}
    \end{subfigure}
    \hfill
    \begin{subfigure}[t]{0.32\textwidth}
        \centering
        \includegraphics[width=\textwidth]{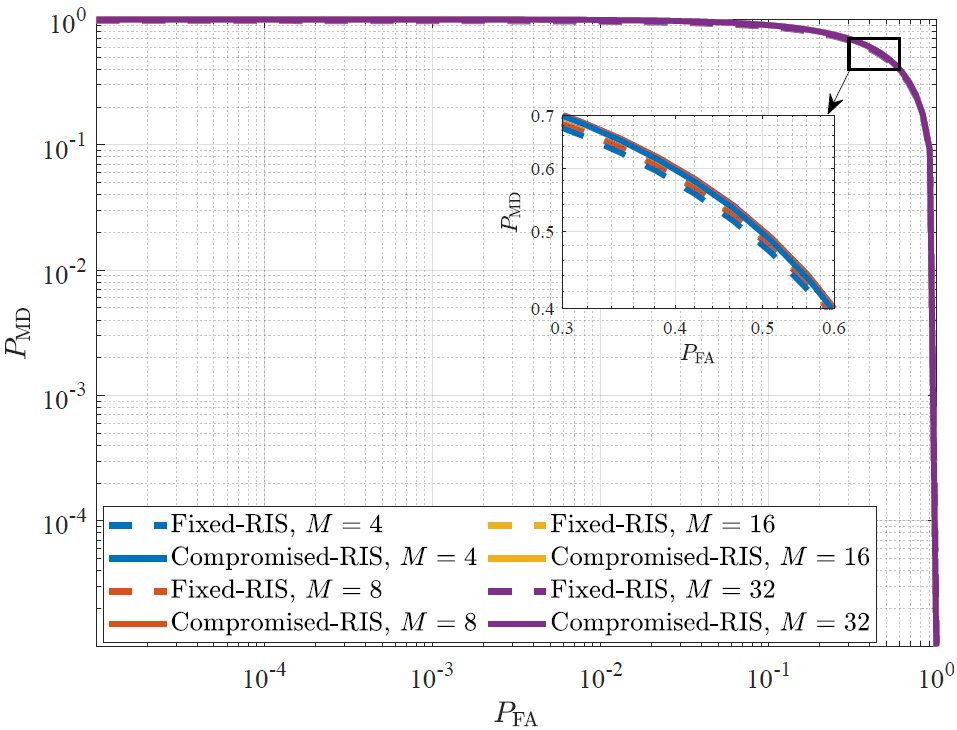}
        \subcaption{DET curves for $L_G=1$}
        \label{fig2b}
    \end{subfigure}
    \hfill
    \begin{subfigure}[t]{0.33\textwidth}
        \centering
        \includegraphics[width=\textwidth]{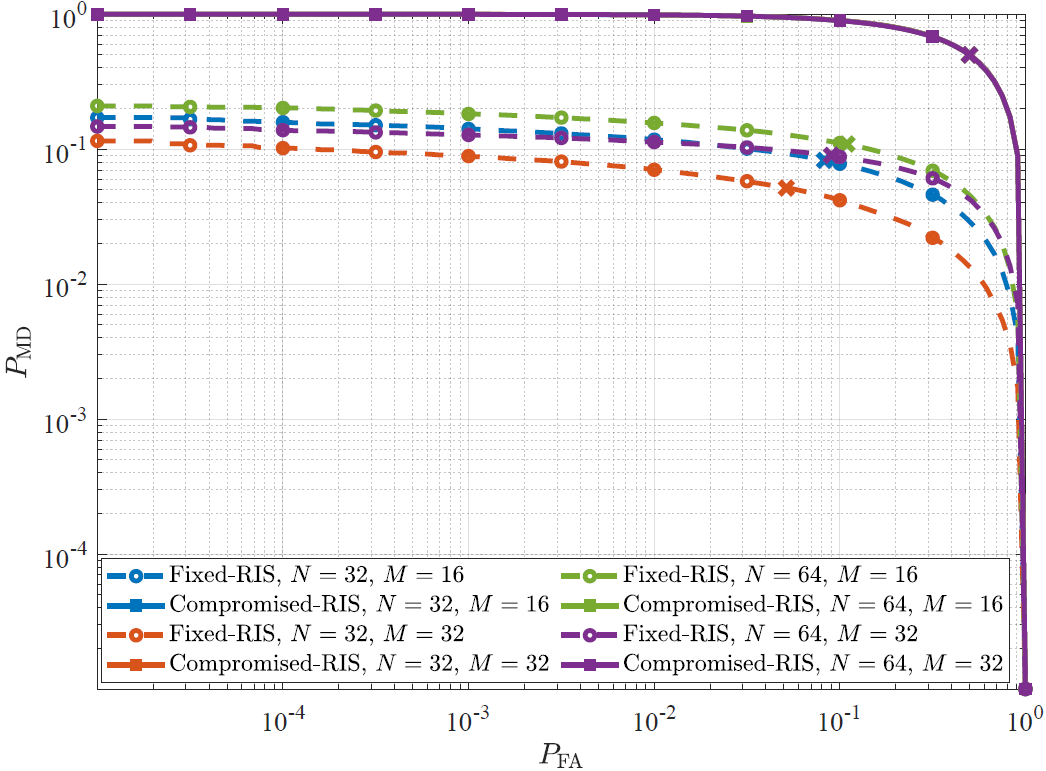}
        \subcaption{DET curves for $L_G=3$}
        \label{fig2c}
    \end{subfigure}
    \caption{Performance comparison between the fixed-RIS and compromised-RIS attacks:
    (a) channel mismatch $\zeta$ versus the number of RIS--Bob paths $L_G$
    for different values of $N$;
    (b) DET curves for a single-path RIS--Bob channel with
    $L_G=1$, $N=32$, and $M\in\{4,8,16,32\}$;
    and (c) DET curves for a multipath RIS--Bob channel with
    $L_G=3$, $N\in\{32,64\}$, and $M\in\{16,32\}$.} 
\label{fig:performance}
\vspace{-7mm}
\end{figure*}

Fig. \ref{fig2a} shows the optimized channel mismatch as a function of the number of RIS-Bob paths $L_G$, for $N\in\{16,32,64,128\}$. When $L_G=1$, both schemes achieve a mismatch close to zero. In this case, the rank-one RIS-Bob channel forces Alice’s and Eve’s cascaded channels to lie in the same spatial direction, and Eve only needs to match a single complex coefficient. As $L_G$ increases, the baseline mismatch increases significantly because a fixed RIS configuration provides insufficient degrees of freedom to reproduce the higher-dimensional multipath signature. In contrast, the joint RIS and precoder optimization maintains a significantly smaller mismatch as $L_G$ increases. As $N$ increases, larger RIS provides Eve with additional controllable phase variables for shaping the forged cascaded channel. This result demonstrates that RIS compromise strengthens Eve's impersonation capability.

The results shown in Figs. \ref{fig2b} and \ref{fig2c} compare the detection-error tradeoff (DET) of the joint RIS and precoder spoofing attack with that of the baseline precoder attack. Each curve represents the misdetection probability $P_{\mathrm{MD}}$ as a function of the false-alarm probability $P_{\mathrm{FA}}$.
For a fixed $P_{\mathrm{FA}}$, a larger $P_{\mathrm{MD}}$ means that Eve is more likely to be accepted as Alice and that the authentication method is less reliable. Here, the corresponding detection probability is $P_D=1-P_{MD}$. Hence, a higher $P_{MD}$ in the DET curves directly corresponds to a lower probability of detecting Eve. In Fig. \ref{fig2b}, which corresponds to the single-path case $L_G=1$, both schemes show similar behavior for varying $M \in \{4, 8, 16, 32\}$, and the curves lie close to the indistinguishability relation $P_{\mathrm{MD}} \approx 1 - P_{\mathrm{FA}}$. We can observe that adding receive antennas does not improve authentication for $L_G=1$, and optimizing the RIS phase shifts provides little advantage over precoder optimization alone. A different behavior is observed in Fig. \ref{fig2c} for the multipath case $L_G=3$. When the RIS configuration is not compromised and remains fixed, Eve cannot accurately reproduce all components of Alice's channel using precoding alone, which results in a lower $P_{\mathrm{MD}}$. When Eve jointly optimizes the RIS phase shifts and the precoder, the forged channel becomes closer to Alice's channel, and the $P_{\mathrm{MD}}$ increases. A larger RIS size further improves the attack because it provides more phase shifts that Eve can control. The cross markers indicate the operating points where $P_{\mathrm{FA}}$ and $P_{\mathrm{MD}}$ are approximately equal. A higher value at these points indicates greater overlap between the legitimate and spoofed channel distributions and, therefore, weaker authentication performance. Overall, these results show that RIS-Bob multipath improves authentication robustness when the RIS remains trusted, but this advantage is significantly reduced when Eve can jointly control the RIS configuration and her transmit precoder.

\section{Conclusion}
This paper investigated RIS-assisted spoofing against channel-based PLA in multipath environments where the attacker Eve tries to impersonate the legitimate user Alice by jointly controlling the RIS phase shifts and her transmit precoder to minimize the mismatch between her forged cascaded channel and Alice’s legitimate cascaded channel. The resulting nonconvex problem was solved using an AO approach to obtain the RIS phase shifts and the transmit precoder to achieve indistinguishability. The analysis showed that, for a single RIS-Bob path, Alice’s and Eve’s channels lie in the same spatial subspace, and exact matching is possible when Eve can reproduce Alice’s channel without exceeding her transmit-power budget. In the multipath scenario, Eve's joint RIS and precoder optimization significantly reduces channel mismatch and increases misdetection probability. The results indicate that the security advantage offered by multipath propagation can be significantly reduced when the RIS is compromised, highlighting the need to secure the RIS configuration.

\bibliographystyle{IEEEtran}
\bibliography{PLA}

\end{document}